\documentclass[12pt]{article}
\usepackage{geometry}
\usepackage{setspace}
\usepackage[numbers]{natbib}
\usepackage{doc}
\usepackage{url}
\usepackage{graphicx}
\usepackage{epstopdf}
\usepackage{hyperref}
\usepackage{amsthm}
\usepackage{amsmath}
\usepackage{mathtools}
\usepackage{babel}
\usepackage[font=small,labelfont=bf]{caption}
\usepackage{tikz}
\providecommand{\keywords}[1]{\textbf{\textit{Keywords---}} #1}
\newtheorem{theorem}{Theorem}
\newtheorem{lemma}{Lemma}

\newcommand{\area}{\operatorname{area}}
\newcommand{\diam}{\operatorname{diam}}

\title{Traveling Salesman Problems with Star-Shaped Neighborhoods}
\author{Bogdan Armaselu \\
barmaselub@gmail.com}
\date{}

\begin{document}

\maketitle
\begin{center}

\end{center}

\abstract{
In this paper, we introduce a variation of the Traveling Salesman Problem with Neighborhoods (TSPN), 
called the Traveling Salesman Problem with Star-shaped Neighborhoods (TSP-N-Star).
In TSP-N-Star, we are given a set of $\alpha$-fat, pairwise-disjoint star-shaped polygons in the Euclidean plane, called neighborhoods, 
and the goal is to find the shortest tour that visits all these neighborhoods.
In addition, we solve a variant of TSP-N-Star called Sequence Traveling Salesman Problem with Star-shaped Neighborhoods (Seq-TSP-N-Star),
which asks for the shortest sequence of edges that visits all these neighborhoods.
For TSP-N-Star, we give a polynomial-time approximation for neighborhoods of arbitrary sizes.
Its approximation factor is constant when the polygons and their kernels have bounded fatness and the ratio of each polygon's diameter to its kernel's diameter is bounded by a fixed constant.
For Seq-TSP-N-Star, we give approximation algorithms for comparable-size and arbitrary-size neighborhoods.
 }


\section{Introduction and Motivation}
\label{s:intro}

In the Traveling Salesman Problem with Neighborhoods (TSPN), geometric regions replace the point sites of Euclidean TSP.
The objective is to find a shortest tour that visits every region.

In this paper, the neighborhoods are pairwise-disjoint, $\alpha$-fat, star-shaped polygons.
We study two problems on these neighborhoods.
TSP with Star-shaped Neighborhoods (TSP-N-Star) asks for a shortest tour that visits every neighborhood.
Sequence-TSP with Star-shaped Neighborhoods (Seq-TSP-N-Star) instead asks for a shortest open sequence of edges, with free movement inside each visited neighborhood.
Section~\ref{s:definitions} gives the formal definitions and assumptions.

Seq-TSP-N-Star has immediate applications in sightseeing, where the goal is to find a tour that visits a planar set of sites with known visit times.
In this case, the total visit time can be dropped, so the goal becomes finding a TSP edge sequence that visits the given sites.

\subsection{Related work}
\label{ss:related-work}

The Traveling Salesman Problem (TSP) is foundational in combinatorial optimization and theoretical computer science, proven to be NP-hard by Karp \cite{Karp}.
In fact, general TSP cannot be approximated within any constant factor in polynomial time unless P = NP, as proved by Sahni et al. \cite{Sahni}.
The current best-known inapproximability bounds are $\frac{123}{122}$ by Karpinski et al. \cite{Karpinski}.
Consequently, research on approximation algorithms has focused on natural, structured variants of the problem.

The landmark Christofides algorithm \cite{Christofides} combines a minimum spanning tree with a minimum-weight perfect matching on odd-degree vertices to achieve a $\frac{3}{2}$-approximation.
This $\frac{3}{2}$ barrier stood for over four decades until Karlin et al. \cite{Karlin} introduced a randomized algorithm using maximum-entropy spanning tree distributions to achieve a $(\frac{3}{2} - \epsilon)$-approximation for $\epsilon > 10^{-36}$, 
later derandomized in subsequent work.

Although these variations of TSP have been around for many decades, most of its geometric applications have only recently been considered.
TSP with neighborhoods (TSPN) was introduced by Arkin et al. \cite{Arkin}.
In particular, they focus on the case where the neighborhoods are X-axis-parallel line segments, for which they prove the existence of a $(1.5 \cdot (3 \sqrt{2} + 1))$-factor, polynomial-time approximation.
They also give a $(1.5\sqrt{3^2 + 7^2})-approximation$ for the case of planar translations of a convex region, as well as a $(1.5\sqrt{3^2 + 11^2})-approximation$ for planar translations of a connected region.
Later, Gudmundsson et al. \cite{Gudmundsson} presented an $O(n^2 \log n)$-time, $O(\log k)$-approximation for the general case, 
as well as an algorithm that outputs either an $O(\log k)$-approximation in $O(n \log n)$ time or a $(1 + \epsilon)$-approximation in cubic time, depending on the input.
Dumitrescu et al. gave three approximation algorithms for TSPN \cite{Dumitrescu}:
an $O(1)$-approximation for the case involving arbitrary connected neighborhoods of similar diameters,
an $O(1)$-approximation for the case of infinite straight line neighborhoods,
and a PTAS for the disjoint unit disk case.
Later, Mitchell \cite{Mitchell} came up with a PTAS for TSPN with arbitrary disjoint ``fat" regions (that is, regions $P_i$ of area $\Omega((diam(P_i))^2)$).
For the case of $\alpha$-fat regions, Spirkl \cite{Spirkl} bridged the gap in \cite{Mitchell}.
de Berg et al. \cite{deBerg} presented the first polynomial-time constant-factor approximation algorithm for disjoint convex fat neighborhoods of arbitrary size.
Toth et al. \cite{Toth} consider extensions to the $d$-dimensional case. 
Given a set of $n$ hyperplanes in $\mathcal{R}^d$, they show how to compute a tour whose length is at most $O(OPT)$ in $O(n)$ time for any constant $d$.
For lines, the bounds are $O(\log^3 n) OPT$ in polynomial time, and for unit balls $O(OPT)$ in polynomial time.

Exact algorithms have also been considered. 
Margot et al. \cite{Iacopo} formulate the problem as a non-convex Mixed-Integer Nonlinear Program (MINLP) and solve the case with polyhedral and ellipsoid neighborhoods in 2 and 3 dimensions.

For lower bounds, the current best-known for TSP among lines in $\mathcal{R}^d$ is APX-hardness for any $d \geq 3$ \cite{Antoniadis}.
Moreover, they show that TSP among lines is hard to approximate within a factor of $2 - \epsilon$ for $d = O(\log n)$.
For the general case, \cite{deBerg} proved a lower bound of $\frac{391}{390}$.

An interesting related problem is Generalized TSP (GTSP), where the goal is to find a minimum-cost tour that visits exactly one node from each given cluster of nodes. 
Golden et al. \cite{Golden} propose a genetic algorithm heuristic for GTSP which outperforms the previously known heuristics for GTSP in terms of solution quality and has comparable runtime.

\subsection{Our Contributions}
\label{ss:structure}

Our results are as follows.
\begin{itemize}
\item For TSP-N-Star, we adapt the representative-point construction of \cite{deBerg} to obtain a polynomial-time constant-factor approximation for pairwise-disjoint star-shaped polygons of arbitrary sizes, assuming bounded polygon fatness, bounded kernel fatness, and $\diam(S_i)/\diam(K_i)\leq\beta$ for a fixed constant $\beta$ and every $i$ (Theorem~\ref{thm:tsp-star}).
\item For Seq-TSP-N-Star with neighborhoods of comparable diameter, we adapt the quadtree and spanner framework of \cite{Rao} to obtain a $(1+\epsilon)$-approximation; see Theorem~\ref{thm:seq-similar}.
\item For Seq-TSP-N-Star with neighborhoods of arbitrary diameter, we adapt the guillotine framework of \cite{Mitchell} to obtain a $(1+\epsilon)$-approximation; see Theorem~\ref{thm:seq-arbitrary}.
\end{itemize}

The rest of the paper is organized as follows.
Section~\ref{s:definitions} gives the formal problem definitions, assumptions, and notation.
Section~\ref{s:tsp-star} presents and analyzes the TSP-N-Star algorithm.
Sections~\ref{s:seq-similar} and \ref{s:seq-arbitrary} present and analyze the two Seq-TSP-N-Star algorithms.
Section~\ref{s:conclusion} concludes the paper.

\section{Problem Definitions and Preliminaries}
\label{s:definitions}

\subsection{Input Model and Assumptions}

The input is a family $\mathcal{S}=\{S_1,\dots,S_n\}$ of pairwise-disjoint, star-shaped polygonal neighborhoods in the Euclidean plane.
Each neighborhood has at most $h$ vertices, and all input vertices are in general position.
Unless stated otherwise, every neighborhood is $\alpha$-fat.

\textbf{Definition 1} \cite{Stappen}
A planar object $\sigma$ is \textit{$\alpha$-fat} if, for every disk $D$ whose center lies in $\sigma$ and whose boundary intersects $\sigma$,
\[
\area(D) \leq \alpha\,\area(\sigma \cap D).
\]
Note that $\alpha \geq 4$ for all planar objects.

\begin{figure}[htbp]
  \centering
  \begin{tikzpicture}[x=1.35cm,y=1cm,font=\small]
  \path[draw,thick,fill=blue!7]
    (0,0) -- (4,0) -- (4,1.35) -- (1.55,1.35)
    -- (1.55,3.15) -- (0,3.15) -- cycle;
  \path[draw=teal!70!black,fill=teal!23] (0,0) rectangle (1.55,1.35);
  \node[teal!60!black] at (0.49,0.28) {$K_i$};
  \node at (0.75,2.8) {$S_i$};
  \draw[teal!65!black,dashed,thick] (0.83,0.68) -- (0.99,2.41)
    (0.83,0.68) -- (3.52,0.98);
  \fill[teal!65!black] (0.83,0.68) circle (1.8pt) node[above left] {$p$};
  \fill (0.99,2.41) circle (1.5pt) node[right] {$q_1$};
  \fill (3.52,0.98) circle (1.5pt) node[below] {$q_2$};
\end{tikzpicture}
  \caption{An L-shaped polygon $S_i$ and its shaded kernel $K_i$.
    Every segment from $p\in K_i$ to a point of $S_i$ lies inside $S_i$;
    two examples, $[p,q_1]$ and $[p,q_2]$, are shown.}
  \label{fig:star-kernel}
\end{figure}
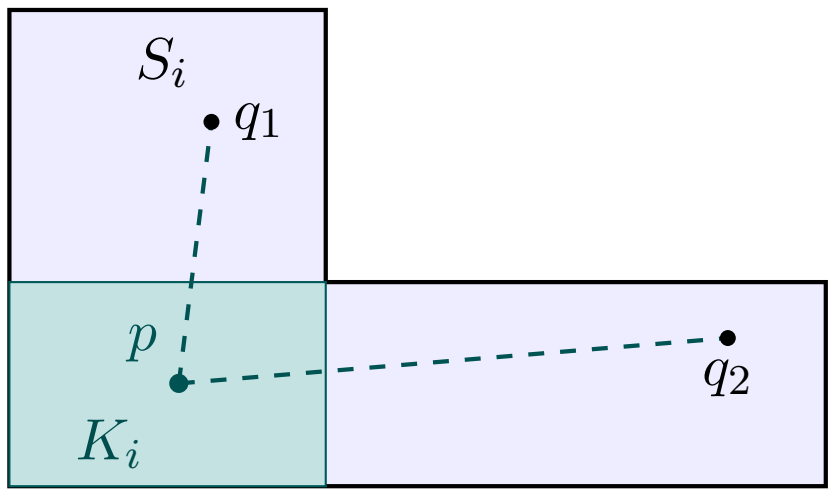

The \textit{kernel} of $S_i$ is
\[
K_i=\{p\in S_i : [p,q]\subseteq S_i \text{ for every }q\in S_i\}.
\]
Each $K_i$ is convex.
Figure~\ref{fig:star-kernel} illustrates the kernel of an L-shaped neighborhood.

For the TSP-N-Star algorithm, we additionally assume that every $K_i$ has nonempty interior and bounded fatness.
For the constant-factor guarantee, we also require $\frac{\diam(S_i)}{\diam(K_i)} \leq \beta$ for every $i$, where $\beta$ is a fixed constant independent of the input.
This diameter-ratio condition is not imposed on Seq-TSP-N-Star.

\subsection{TSP-N-Star}

A tour is a closed polygonal curve.
It visits $S_i$ if two consecutive tour edges meet at a point of $S_i$.
TSP-N-Star asks for a minimum-length tour that visits every neighborhood in $\mathcal{S}$.

\subsection{Seq-TSP-N-Star}

\begin{figure}[htbp]
  \centering
  \begin{tikzpicture}[x=1.12cm,y=1cm,font=\small,
  paid/.style={very thick,blue!65!black,->,>=stealth}]
  \def\visitpolygon{(0.65,0) -- (3.15,0) -- (3.15,1.05)
    -- (2.12,1.05) -- (2.12,1.85) -- (0.65,1.85) -- cycle}
  \path[draw,thick,fill=blue!7] \visitpolygon;
  \node at (1.21,1.34) {$S_i$};
  \coordinate (P) at (1.85,0);
  \draw[paid] (0,-1) -- node[above left] {$e_j$} (P);
  \draw[paid] (P) -- node[above right] {$e_{j+1}$} (3.83,-1);
  \fill (P) circle (1.8pt) node[above] {$p$};
  \node at (1.93,-1.47) {(a) TSPN visit};
  \begin{scope}[xshift=5.75cm]
    \path[draw,thick,fill=blue!7] \visitpolygon;
    \node at (1.21,1.34) {$S_i$};
    \coordinate (A) at (1.02,0);
    \coordinate (B) at (2.83,0);
    \draw[paid] (0,-1) -- node[above left] {$e_j$} (A);
    \draw[paid] (B) -- node[above right] {$e_{j+1}$} (3.83,-1);
    \draw[teal!65!black,dashed,thick,->,>=stealth]
      (A) -- (1.32,0.42) -- node[above] {\scriptsize zero cost} (2.52,0.42) -- (B);
    \fill (A) circle (1.8pt) node[below right] {$p_1$};
    \fill (B) circle (1.8pt) node[below left] {$p_2$};
    \node at (1.93,-1.47) {(b) Seq-TSP-N-Star traversal};
  \end{scope}
\end{tikzpicture}
  \caption{(a) In a TSPN tour, the two illustrated edges meet at the same point $p$ in $S_i$.
    (b) In a Seq-TSP-N-Star traversal, one edge arrives at $p_1$ and the next leaves from $p_2$.
    The dashed connector is movement inside $S_i$ and contributes zero to the sequence cost.}
  \label{fig:visit-comparison}
\end{figure}
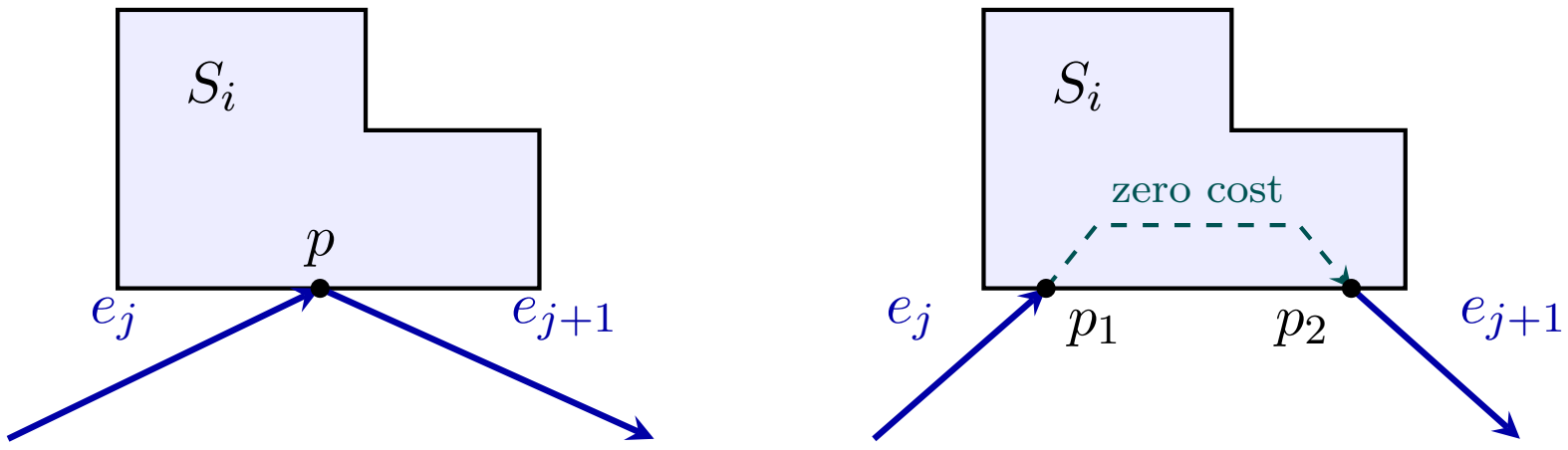

A TSP edge sequence is an ordered open sequence $\mathcal{E}=(e_1,\dots,e_k)$.
For every pair of consecutive edges $e_j$ and $e_{j+1}$, an endpoint of $e_j$ and an endpoint of $e_{j+1}$ must belong to the same neighborhood.
Movement between any two points in the same neighborhood has zero cost, so these two endpoints need not coincide.
No connectivity condition is imposed between $e_k$ and $e_1$, and neighborhoods may be revisited.
An edge that crosses a neighborhood also visits that neighborhood.
A sequence is feasible if it satisfies the consecutive-edge connectivity condition and visits every neighborhood in $\mathcal{S}$.
Its cost is the sum of the Euclidean lengths of its edges.
Seq-TSP-N-Star asks for a minimum-cost feasible edge sequence.
Figure~\ref{fig:visit-comparison} contrasts the two ways of visiting a neighborhood.

\subsection{A Basic Observation}

For two neighborhoods, say $S_1$ and $S_2$, note that the optimal tour(resp., edge) is simply the shortest line segment between $S_1$ and $S_2$, traveled both ways.
Denote by $p_1$ (resp., $p_2$) the endpoints of this segment.
We have the following cases.

\textbf{Case 1}.
$p_1$ and $p_2$ are convex vertices of $S_1$ (resp., $S_2$).
In this case, $p_1$ and $p_2$ are unique.

\textbf{Case 2}.
$p_1$ is a convex vertex of $S_1$ and $p_2$ is inside an edge of $S_2$ (or vice versa).
In this case, $p_1$ and $p_2$ are unique.

\textbf{Case 3}.
$p_1$ and $p_2$ are inside a boundary edge $f_{1,j}$ of $S_1$ (resp., $f_{2,\ell}$ of $S_2$).
In this case, there could be infinitely many such pairs $(p_1, p_2)$, as subedges of $f_{1,j}$ may be parallel to subedges of $f_{2,\ell}$.

\textbf{Observation}.
For any edge $e_t$ of an optimal Seq-TSP-N-Star solution
$\mathcal{E}=(e_1,\dots,e_k)$, the endpoints of $e_t$ lie on the boundaries of two distinct neighborhoods.

\textbf{Proof}.
If both endpoints lie on the boundary of the same neighborhood, deleting $e_t$ produces a shorter feasible solution.
If an endpoint $p$ lies in the interior of $S_i$, then $e_t$ intersects $\partial S_i$ at a point $x$; replacing the portion from $p$ to $x$ shortens the solution.
\qed

\section{TSP-N-Star}
\label{s:tsp-star}

\begin{theorem}
\label{thm:tsp-star}
Let $\mathcal{S}$ be a family of pairwise-disjoint, $\alpha$-fat, star-shaped polygons whose kernels have nonempty interior and bounded fatness.
The algorithm below computes a TSP-N-Star tour in polynomial time with approximation ratio
\[
\frac{318780\sqrt{2}}{4\pi}\lambda\alpha'^3,
\]
where $\alpha'=\max_i\alpha'_i$ is the maximum kernel fatness and
$\lambda=\max_i\diam(S_i)/\diam(C_i)$, with $C_i$ a largest disk contained in $S_i$.
In particular, the approximation factor is constant for fixed $\alpha$, $\alpha'$, and $\beta$ when $\diam(S_i)/\diam(K_i)\leq\beta$ for every $i$.
\end{theorem}

To see why these assumptions bound $\lambda$, let $d=\diam(K_i)$.
A disk of radius $\frac{d}{2}$ centered at a diameter endpoint intersects $\partial K_i$ on its boundary, so $\area(K_i)\geq\pi \frac{d^2}{4\alpha'_i}$.
Let $a$ be the greatest distance from a point of $K_i$ to the line through the diameter segment.
The projection of $K_i$ onto this line has length $d$, so $\area(K_i)\leq 2da$.
The triangle formed by the diameter segment and a point attaining distance $a$ lies in $K_i$ by convexity.
Its area is $\frac{d a}{2}$, and its perimeter is at most $3 d$, so its inradius is at least $a/3$.
Consequently, $C_i$ has diameter at least $\frac{2 a}{3} \geq \pi \frac{d}{12\alpha'_i}$, and $\lambda\leq 12 \frac{\beta\alpha'}{\pi}$.

\subsection{Algorithm}

We compute an approximate tour $\tau^K$ for the set $\{K_i: i = 1, \dots, n \}$ using the algorithm in \cite{deBerg}.
Now, we show how to compute an approximate tour $\tau^V$ for TSP-N-Star.

\textbf{Definition 2}
Given a neighborhood $S_i$ and a boundary edge $f$ of $S_i$, the \textit{slab} of $S_i$, denoted $slab(f)$, 
is the region outside of $S_i$ bounded by $f$, and the two parallel lines going through each of the endpoints $p, q$ of $f$ that are perpendicular to the line segment $pq$.

For every $K_i$, we split its boundary $\partial K_i$ into a circular sequence of $t_i$ (curved) lines called \textit{edges} as described in \cite{deBerg}.
Here $t_i$ is chosen to be at least $\frac{\pi}{\arctan{\frac{\pi}{21 \alpha'_i}}}$, where $\alpha'_i$ is the fatness of $K_i$.

For each boundary piece $f_{i,j}$ of $K_i$, we consider the following \textit{representative points} for $f_{i,j}$:

\begin{itemize}
\item all representative points for $f_{i,j}$ as described in \cite{deBerg} .
\item one or two additional "guards", defined as follows. 
Assume a set of lines parallel to and within $slab(f_{i,j})$ exists that stabs all neighborhoods in $\mathcal{S}$. 
These lines form a subslab of $slab(f_{i,j})$, and the guards are the intersection points of the lines bounding this subslab and $f_{i,j}$. 
Conversely, if no such stabbing lines exist, there must be a line $l$ within $slab(f_{i,j})$ parallel to $slab(f_{i,j})$ that acts as a separator, 
placing at least one neighborhood $S_i$ completely within each of its half-planes. 
In this scenario, the guard is $l \cap f_{i,j}$.
\item an additional "anchor", which is the point on $K_i$ closest to any $S_{i'}$.
\end{itemize}

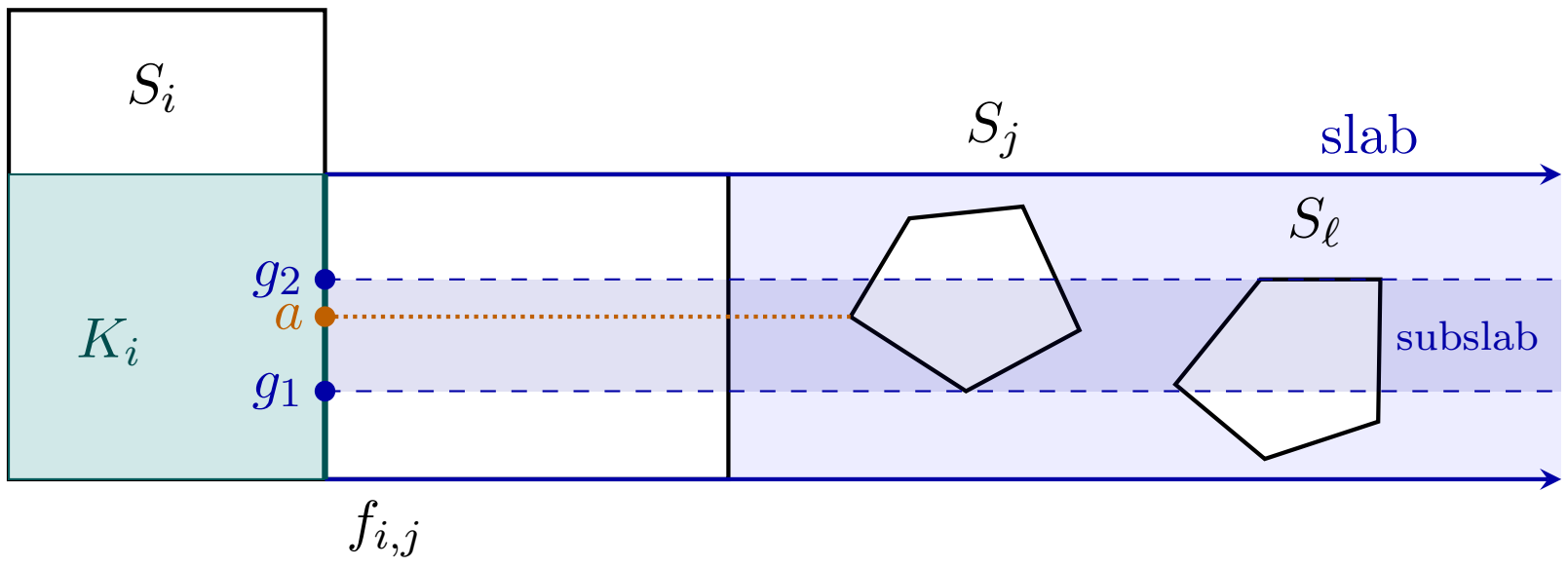
\begin{figure}[htbp]
  \centering
  \begin{tikzpicture}[x=1.48cm,y=1.15cm,font=\small]
  \fill[blue!7] (1.45,0) rectangle (7.12,1.8);
  \path[draw,thick,fill=white]
    (0,0) -- (3.3,0) -- (3.3,1.8) -- (1.45,1.8)
    -- (1.45,2.77) -- (0,2.77) -- cycle;
  \path[draw=teal!70!black,fill=teal!18] (0,0) rectangle (1.45,1.8);
  \path[draw,thick,fill=white]
    (3.86,0.96) -- (4.39,0.52) -- (4.91,0.88) -- (4.65,1.61)
    -- (4.13,1.54) -- cycle;
  \path[draw,thick,fill=white]
    (5.35,0.56) -- (5.76,0.12) -- (6.28,0.34) -- (6.29,1.18)
    -- (5.74,1.18) -- cycle;
  \fill[blue!60!black,opacity=0.12] (1.45,0.52) rectangle (7.12,1.18);
  \draw[blue!65!black,thick,->,>=stealth] (1.45,0) -- (7.12,0);
  \draw[blue!65!black,thick,->,>=stealth] (1.45,1.8) -- (7.12,1.8);
  \draw[blue!65!black,dashed] (1.45,0.52) -- (7.12,0.52)
    (1.45,1.18) -- (7.12,1.18);
  \draw[teal!65!black,very thick] (1.45,0) -- (1.45,1.8);
  \draw[orange!75!black,densely dotted,thick] (1.45,0.96) -- (3.86,0.96);
  \fill[blue!65!black] (1.45,0.52) circle (2pt) node[left] {$g_1$};
  \fill[blue!65!black] (1.45,1.18) circle (2pt) node[left] {$g_2$};
  \fill[orange!75!black] (1.45,0.96) circle (2pt) node[left] {$a$};
  \node[teal!60!black] at (0.46,0.81) {$K_i$};
  \node at (0.66,2.31) {$S_i$};
  \node[below right] at (1.45,0) {$f_{i,j}$};
  \node[above] at (4.52,1.77) {$S_j$};
  \node[above] at (5.99,1.25) {$S_\ell$};
  \node[above,blue!65!black] at (6.24,1.8) {slab};
  \node[blue!65!black] at (6.69,0.85) {\scriptsize subslab};
\end{tikzpicture}
  \caption{A slab extending from the kernel boundary piece $f_{i,j}$.
    The horizontal lines in the darker subslab intersect all three neighborhoods.
    The two limiting lines meet $f_{i,j}$ at the guards $g_1$ and $g_2$.
    The dotted segment joins the anchor $a\in K_i$ to a closest point of the neighboring polygon $S_j$.}
  \label{fig:slab-guards-anchor}
\end{figure}

Figure~\ref{fig:slab-guards-anchor} shows the construction when stabbing lines exist.

For each representative point $p_k$ of $K_i$ located on $f_{i,j}$, 
we draw a line $l(p_k)$ from $p_k$ to the boundary of $S_i$, perpendicular to the straight line connecting the endpoints of $f_{i,j}$.
Let $v(p_k) = l(p_k) \cap \partial S_i$, and let $V_i = \{v(p_k): p_k \text{ is a representative point of some } f_{i,j} \subset \partial K_i\}$.

We then set $\tau^V$ to be the Group-TSP tour computed by the algorithm in \cite{Slavik} on the family of representative-point sets $\mathcal{V} = \{V_i: i = 1, \dots, n\}$.

\subsection{Approximation Analysis}

Let $\tau^*$ be an optimal tour for TSP-N-Star on $S_1,\dots,S_n$.
We have
\[
\frac{|\tau^V|}{|\tau^*|}\leq \rho(1+\delta),
\]
where $\rho$ is the approximation ratio of the algorithm in \cite{Slavik} and
$\delta$ is the excess length of an optimal Group-TSP tour $\tau^{V*}$ on $\mathcal{V}$ relative to $\tau^*$.

By construction, $|V_i|\leq 6t_i+2$, so
\[
\rho\leq \frac{3(6\max_i t_i+2)}{2}.
\]
For any pair $S_i,S_{i'}$, the segment between them in $\tau^{V*}$ is no longer than
\[
(\diam(S_i)+\diam(S_{i'}))\sqrt{2}
\leq \sqrt{2}\,l_{i,i'}(\lambda_i+\lambda_{i'}),
\]
where $l_{i,i'}$ is the segment between $K_i$ and $K_{i'}$ on the TSPN tour computed using \cite{deBerg},
$\lambda_i=\diam(S_i)/\diam(C_i)$, and $C_i$ is a largest disk contained in $S_i$.
By \cite{deBerg},
\[
l_{i,i'}\leq
1+\left(4+\frac{20\max_i\alpha_i}{\pi}\right)\max\{t_i,t_{i'}\}.
\]
Therefore,
\[
\delta\leq \sqrt{2}\left(4+\frac{20\alpha'}{\pi}\right)t\lambda,
\]
where $\alpha'=\max_i\alpha'_i$, $t=\max_i t_i$, and $\lambda=\max_i\lambda_i$.
Combining the bounds gives
\[
\frac{|\tau^V|}{|\tau^*|}
\leq
\frac{3\sqrt{2}}{2}\lambda(6t+2)
\left(1+\left(4+\frac{20\alpha'}{\pi}\right)t\right).
\]
Since $t\geq \pi/\arctan(\pi/(21\alpha'))$, the claimed bound in Theorem~\ref{thm:tsp-star} follows.

\section{Seq-TSP-N-Star: Comparable Sizes}
\label{s:seq-similar}

Note that there is a straightforward polynomial-time approximation as follows.
After computing the pairwise distances between the neighborhoods with obstacles, 
compute a shortest TSP path visiting all neighborhoods on the resulting distance matrix.
However, note that this distance matrix does not have the metric property,
which begs the question whether Seq-TSP-N-Star is hard to approximate within any constant factor,
since the pairwise distances may not violate the triangle inequality by arbitrarily large factors,
as these factors depend on the neighborhood sizes and distances.
Because this reduction does not provide a controlled approximation guarantee,
we instead develop algorithms that exploit the geometric structure and fatness of the neighborhoods.

Assume that
\[
\frac{d_{\max}}{d_{\min}}\leq\Delta
\]
for a constant $\Delta>1$, where $d_{\min}$ and $d_{\max}$ are the minimum and maximum input-neighborhood diameters.

\begin{theorem}
\label{thm:seq-similar}
For fixed $\epsilon,\alpha$, and $\Delta$, the algorithm below computes a $(1+\epsilon)$-approximation for Seq-TSP-N-Star in
$O(hn\log(hn))$ time.
The quadtree construction is randomized and can be derandomized using the method of \cite{Rao}.
\end{theorem}

\subsection{Algorithm}

For the case in which the neighborhoods are of similar sizes, 
our algorithm leverages some of the ideas presented in \cite{Rao} for finding an optimal tour on a set of sites in the Euclidean plane and adapts them to our case.
That is, sites are replaced with star-shaped neighborhoods and the tour is replaced with a sequence of edges between the neighborhoods.

\textbf{Sketch of the Algorithm in \cite{Rao}}

In a nutshell, the algorithm in \cite{Rao} works as follows on a set of $n$ sites.

First, compute a $(1 + \epsilon)$-spanner in the set of input sites.
Then, form a quadtree decomposition of a square that contains all input sites and is randomly shifted such that all sites lie on a grid of $L = O(n / \epsilon)$ lines.
At each level, the current cell of the quadtree is split into four square sub-cells of the same side length, 
and the recursion stops when there is at most one site per cell.
After that, use a series of patchings to modify the spanner to ensure that the modified graph has an additional length no more than $O(|MST| \epsilon)$, 
where $MST$ is the minimum spanning tree of the input sites.
To do that, the algorithm cuts some edges of the spanner at cell boundaries and adds at most three line segments to reconnect these edges in such a way that:

(1) the total length of the added line segments is $1 / b$ times the original length of the spanner,

(2) the boundary of each quadtree cell is intersected by the edges of the resulting graph at most $O(b)$ times.

With the algorithm sketched above, \cite{Rao} show how to compute a randomized edge sequence in $O(2^{1 / \epsilon} n + n \log n)$ time,
which they prove can be de-randomized to run in $O(2^{1 / \epsilon} n + s n \log n)$ deterministic time.

\textbf{Adapting the Algorithm in \cite{Rao}}

We adapt the algorithm in \cite{Rao} to our case as follows.

\begin{itemize}
\item \textbf{Step 1}. Discretize the neighborhood boundaries into point clusters $(V_1, \dots, V_n)$.
\item \textbf{Step 2}. Build a $(1 + \epsilon)$-spanner $G = (V, E_G)$ on $V = \cup_{i=1}^{n}V_i$ with zero-cost internal edges.
\item \textbf{Step 3}. Build a randomly shifted quadtree $Q$ on the input neighborhoods.
\item \textbf{Step 4}. Place $p = O(\frac{1} {\epsilon})$ portals $U_1, \dots, U_p$ on $Q$ by applying the Patching Lemma in \cite{Rao} on $G$.
\item \textbf{Step 5}. Modify the dynamic program in \cite{Rao} to work on the point set $U_1, \dots, U_p$, the quadtree $Q$, and the $(1 + \epsilon)$-spanner $G$.
\end{itemize}

Now we describe each of the steps outlined above in more detail.

\textbf{Step 1. Discretizing the neighborhood}

Because internal traversal is free, 
any optimal solution only needs to touch the boundary $\partial S_i$ of each neighborhood $S_i$.
We replace each continuous neighborhood $S_i$ with a discrete set of candidate contact points $V_i \subset S_i$ as follows.

\textbf{Step 1.1}. Set $V_i$ to the set of vertices of $S_i, \forall{S_i}$.

\textbf{Step 1.2}. Overlay a uniform grid of step size $\delta = \frac{\epsilon d_{\min}}{c \sqrt{2}}$, for some constant $c > 0$.

\textbf{Step 1.3}. For each $S_i$, add all intersections between the grid and $\partial S_i$ to $V_i$.

We have the following lemma.

\begin{lemma}
\label{lemma:seq-tsp-n-star-similar-sizes-step1}
 $|V_i| = O(h + \frac{\Delta \alpha}{\epsilon}), \forall{V_i}$.
\end{lemma}

\textbf{Proof}
Let $S_i$ be an input neighborhood. 
By definition of $\alpha$-fatness, for every disk $D$ centered inside $S_i$ that crosses $\partial S_i$, we have 

$\area(D \cap S_i) \geq \frac{\area(D)}{\alpha}$

Since $S_i$ is star-shaped, it follows that every vertex $v \in D \cap S_i$ makes an angle of $\Omega(\frac{1}{\alpha})$.
Since this property is met for every disk $D$ as defined above, 
all vertices of $S_i$ make an angle of at least $\Omega(\frac{1}{\alpha})$.
This in turn puts an upper bound of $O(\diam(S_i) \alpha) = O(\Delta d_{\min} \alpha)$ on the perimeter of $S_i$.
Since the grid step size is $\delta = \frac{\epsilon d_{\min}}{c \sqrt{2}}$, there are 

$O(\frac{\Delta d_{\min} \alpha}{\delta}) = O(\frac{\Delta d_{\min} \alpha c \sqrt{2}}{\epsilon d_{\min}}) = O(\frac{\Delta \alpha}{\epsilon})$

intersections between the grid and $\partial S_i$.
Since there are at most $h$ vertices, the result follows.
\qed

Note that shifting any continuous contact point on $\partial S_i$ to its nearest point in $V_i$ adds at most $O(\epsilon d_{\min})$ length per $S_i$.
Since the neighborhoods are disjoint and $\alpha$-fat, $OPT = \Omega(n d_{\min})$, 
so the total snapping error is bounded by $O(\epsilon OPT)$.

\textbf{Step 2. Building the light spanner}

We build a light $(1 + \epsilon)$-spanner $G = (V, E_G)$ on the discretized point set $V = \cup_{i=1}^n V_i$ as follows.

\textbf{Step 2.1}. 
For each polygon $S_i$, 
connect all points in $V_i$ using a star graph (or spanning tree) centered at a kernel point $p_i \in K_i$, 
assigning every edge a weight of 0 and adding it to $E_G$. 
Because $S_i$ is star-shaped, 
the straight segments from $p_i$ to every boundary point $v \in V_i$ lie entirely inside $S_i$.

\textbf{Step 2.2}. 
Construct a standard Euclidean $(1 + \epsilon)$-spanner $G$ (such as a greedy spanner or WSPD-based spanner) on $V$, 
keeping only edges between distinct clusters $V_i \neq V_j$ and adding them to $E_G$.

\begin{lemma}
 $w(E_G) = O(\frac{\alpha^2}{\epsilon} OPT)$.
\end{lemma}

\textbf{Proof}
By definition, 

$d_{\min} \leq diam(S_i) \leq \Delta d_{\min}, \forall{S_i}$

By Definition 2 of $\alpha$-fatness ($\alpha > 1$),
every neighborhood $S_i$ contains an inscribed disk $D^{in}_i \subset S_i$ of radius $\rho_i$ 
and is contained in a concentric outer disk $D^{out}_i \subset S_i$ of radius $R_i$ such that:

$\frac{R_i}{\rho_i} \leq \alpha$

Since $R_i \geq \frac{d_{\min}}{2}$, $\rho_i$ is bounded below by

$\frac{R_i}{\alpha} \geq \frac{d_{\min}}{2 \alpha}$

Consequently, for every $S_i$ we have

$\area(S_i) \geq \area(D^{in}_i) = \pi \rho_i^2 \geq \frac{\pi d_{\min}^2}{4 \alpha^2}$

Consider any disk $B(C, \rho)$ of radius $\rho \geq d_{\min}$ centered at an arbitrary point $C$ in the plane.
To see how many neighborhoods can intersect $B(C, \rho)$, we make the following observations:

1. If $S_i$ intersects $B(C, \rho)$, 
then because $\diam(S_i) \leq \Delta d_{\min}$, 
the entire $S_i$ and thus its inscribed disk $D^{in}_i$ must lie completely inside the slightly larger concentric disk $B(C, \rho + \Delta d_{\min})$.

2. Because the neighborhoods are pairwise disjoint,
their inscribed disks are also pairwise disjoint.

3. By comparing the total area of the enclosing disk to the minimum area of each inscribed disk, 
the number $k$ of neighborhoods intersecting $B(C, \rho)$ is bounded by

$k \leq \frac{\area(B(C, \rho + \Delta d_{\min}))}{\min_i{\area(D^{in}_i)}} = \frac{\pi (\rho + \Delta d_{\min}) ^2}{\pi d_{\min}^2} \cdot (4 \alpha^2) = 4 \alpha^2 (\Delta + \frac{\rho}{d_{\min}})^2$.

Since $\rho = O(d_{\min})$, it follows that $O(\Delta^2 \alpha^2)$ neighborhoods can intersect it.

Since $\Delta = O(1)$ and $G$ is a $(1 + \epsilon)$-spanner, the result follows.
\qed

\textbf{Step 3. Building the quadtree}

We enclose all neighborhoods in a bounding box $B$ of side length $L$,
shifting distances so $L = poly(\frac{n}{\epsilon})$,
and build a randomly shifted quadtree $Q$ down to cell size $\delta$.

\textbf{Step 4. Placing the portals}

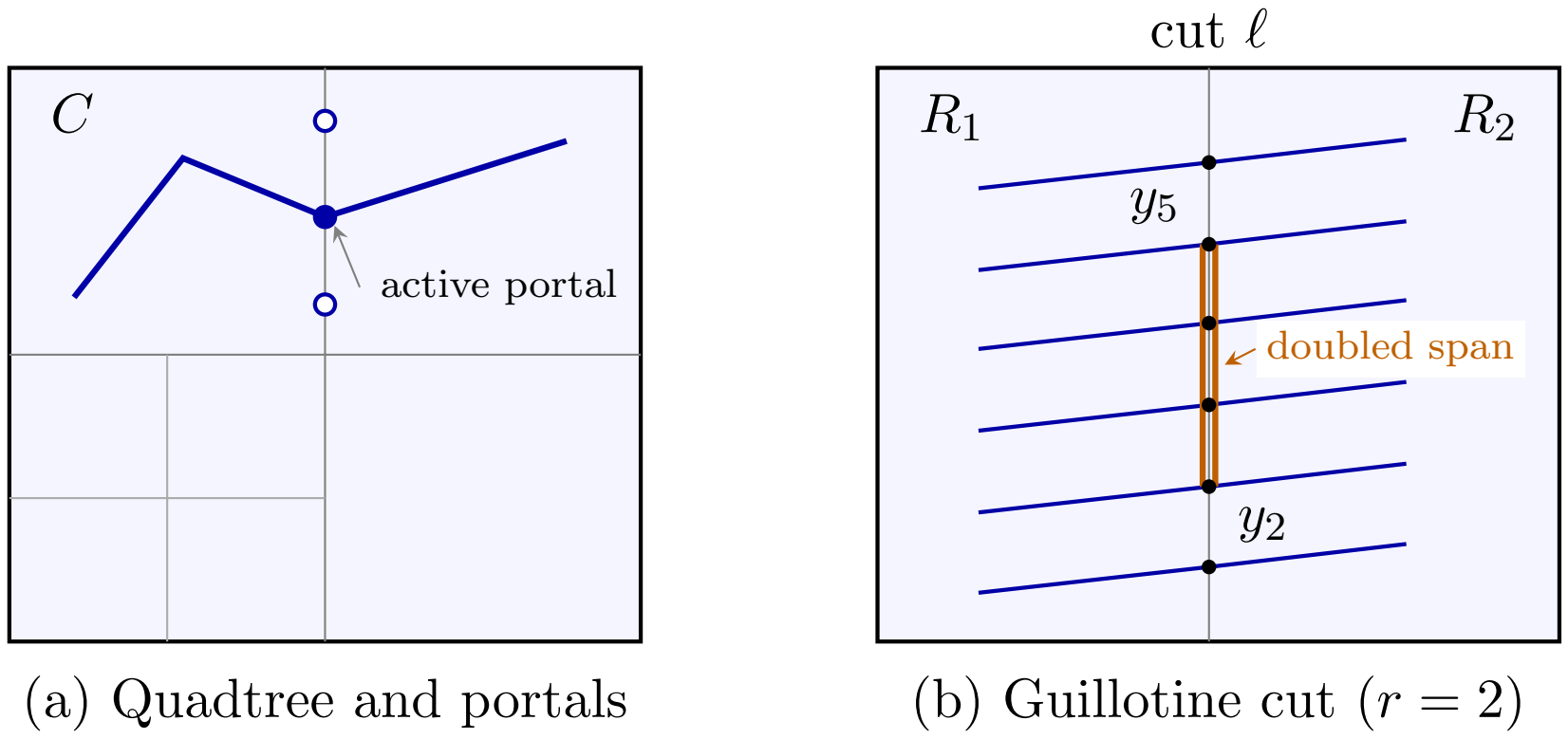
\begin{figure}[htbp]
  \centering
  \begin{tikzpicture}[x=1.1cm,y=1cm,font=\small]
  \path[draw,thick,fill=blue!4] (0,0) rectangle (4,4);
  \draw[gray] (0,2) -- (4,2) (2,0) -- (2,4);
  \draw[gray!65] (1,0) -- (1,2) (0,1) -- (2,1);
  \draw[blue!65!black,very thick]
    (0.41,2.4) -- (1.1,3.37) -- (2,2.96) -- (3.53,3.49);
  \foreach \y in {2.35,2.96,3.63} {
    \filldraw[fill=white,draw=blue!65!black,thick] (2,\y) circle (2pt);
  }
  \fill[blue!65!black] (2,2.96) circle (2pt);
  \node[anchor=north west] at (0.13,3.96) {$C$};
  \node[anchor=west] (portal) at (2.22,2.47) {\scriptsize active portal};
  \draw[gray,->,>=stealth] (portal.west) -- (2.06,2.90);
  \node at (2,-0.43) {(a) Quadtree and portals};
  \begin{scope}[xshift=6.05cm]
    \path[draw,thick,fill=blue!4] (0,0) rectangle (4.32,4);
    \draw[gray] (2.1,0) -- (2.1,4);
    \node[anchor=north west] at (0.13,3.96) {$R_1$};
    \node[anchor=north east] at (4.19,3.96) {$R_2$};
    \node[above] at (2.1,4) {cut $\ell$};
    \foreach \y in {0.52,1.08,1.65,2.22,2.77,3.34} {
      \draw[blue!65!black,thick] (0.64,{\y-0.18}) -- (2.1,\y)
        -- (3.35,{\y+0.16});
    }
    \draw[orange!75!black,very thick] (2.06,1.08) -- (2.06,2.77)
      (2.14,1.08) -- (2.14,2.77);
    \foreach \y in {0.52,1.08,1.65,2.22,2.77,3.34} {
      \fill (2.1,\y) circle (1.45pt);
    }
    \node[below right] at (2.15,1.08) {$y_2$};
    \node[above left] at (2.05,2.77) {$y_5$};
    \node[orange!75!black,fill=white,inner sep=2pt] (span) at (3.25,2.04)
      {\scriptsize doubled span};
    \draw[orange!75!black,->,>=stealth] (span.west) -- (2.20,1.93);
    \node at (2.16,-0.43) {(b) Guillotine cut ($r=2$)};
  \end{scope}
\end{tikzpicture}
  \caption{(a) A quadtree cell $C$ is split into four children, one of which is subdivided again.
    Circles mark portals along a shared side, and the filled circle marks the portal used by the illustrated path.
    (b) A vertical guillotine cut $\ell$ splits a rectangle into $R_1$ and $R_2$.
    For six crossings and $r=2$, the doubled span extends from the second crossing $y_2$ to the fifth crossing $y_5$.}
  \label{fig:spatial-subdivisions}
\end{figure}

Applying the patching lemma in \cite{Rao} to the light spanner $G$, 
subdivide each quadtree cell boundary so that 
the edge sequence crosses any cell edge at most $b = O(\frac{1}{\epsilon})$ times through a fixed set of $p = O(\frac{1}{\epsilon})$ portals $U_1, \dots, U_p$,
incurring an additional cost of at most $O(\epsilon OPT)$.
Figure~\ref{fig:spatial-subdivisions}(a) illustrates a crossing at an active portal.

\textbf{Step 5. Modified dynamic program}

The standard Rao-Smith dynamic program tracks how paths enter and exit a quadtree cell via portals and requires every point inside the cell to be visited. 
For Seq-TSP-N-Star, we only require at least one point from each cluster $V_i$ to be visited.

Because neighborhoods have comparable diameter $O(\Delta d_{\min})$ and are $\alpha$-fat, 
any quadtree cell $C$ of side length $w \geq d_{\min}$ can be intersected by at most $O(\Delta^2 \alpha^2)$ neighborhoods along its boundary $\partial C$.

At each cell $C$, we perform portal matching and handle the boundary-straddling cluster bits.
For portal matching, note that a pairing of $b$ active portals on $\partial C$ indicates how sequence segments enter and leave $C$ 
(at most $b^{O(b)} = 2^{O(\frac{1}{\epsilon} \log \frac{1}{\epsilon})}$ states).
Because the desired solution is open, the state also records up to two unmatched endpoints.
At the root, the dynamic program accepts one connected path with exactly two endpoints, rather than a closed tour.
For the $k = O(\Delta^2 \alpha^2)$ neighborhoods $S_i$ intersecting $C$
we maintain a binary vector of $k$ bits indicating whether $S_i$ is already visited inside $C$ or must be visited outside $C$.

At a leaf cell of size $\delta$, 
at most $O(\alpha^2)$ neighborhoods are present, 
and zero-cost edges in $E_G$ freely connect any two points of the same $V_i$ inside the cell.

\subsection{Approximation and Running Time}

The snapping, spanner, and portal-patching bounds imply that the generated edge sequence has length at most $(1+\epsilon)OPT$, after rescaling the error parameter by a constant factor.
Building the spanner takes $O(|V|\log|V|)$ time.
With vertex pruning, the dynamic program traverses $O(n)$ nonempty quadtree nodes and spends
$2^{\operatorname{poly}(1/\epsilon,\Delta\alpha)}$ time per node.
Since
\[
|V|=O\left(n\left(h+\frac{\Delta\alpha}{\epsilon}\right)\right),
\]
the running time is
\[
O\left(
n\left(h+\frac{\alpha}{\epsilon}\right)
\log\left(hn+\frac{n\alpha}{\epsilon}\right)
+2^{\operatorname{poly}(1/\epsilon,\Delta\alpha)}n
\right),
\]
which is $O(hn\log(hn))$ for fixed $\epsilon,\alpha$, and $\Delta$.
This proves Theorem~\ref{thm:seq-similar}.

\section{Seq-TSP-N-Star: Arbitrary Sizes}
\label{s:seq-arbitrary}

\begin{theorem}
\label{thm:seq-arbitrary}
For fixed $\epsilon$ and $\alpha$, the algorithm below computes a $(1+\epsilon)$-approximation for Seq-TSP-N-Star in
\[
O(hn)+
\left[n\left(h+\frac{\alpha}{\epsilon}\right)\right]^{O(1/\epsilon)}
2^{O(\alpha^2)}
\]
time.
\end{theorem}

\subsection{Algorithm}

When $\Delta$ is arbitrarily large, 
a single giant neighborhood can straddle many small grid cells while tiny neighborhoods cluster near its boundary. 
To handle this, we adapt Mitchell’s $r$-guillotine PTAS for TSPN on fat regions, with parameter $r = O(1/\epsilon)$ \cite{Mitchell}.
Instead of a fixed-size grid or a global spanner, 
the algorithm uses per-neighborhoods adaptive discretization and recursively partitions the plane with guillotine cuts, 
charging the extra "bridging" segments added along each cut to the length of the edge sequence crossing that cut.

In a nutshell, our algorithm operates as follows.

\begin{itemize}
\item \textbf{Step 1}. Adaptively discretize the boundary of each neighborhood $S_i$ into a set of points $V_i, \forall{i = 1, \dots, n}$.
\item \textbf{Step 2}. Divide the plane into a set of rectangles $R_1, R_2, \dots$ using guillotine subdivisions.
\item \textbf{Step 3}. 
Adapt the dynamic program in \cite{Mitchell} 
to work on the $r$-guillotine subdivisions and the sets $V_i, \forall{i = 1, \dots, n}$
with zero-cost internal traversal on unbounded-diameter neighborhoods.
\end{itemize}

Now we detail each step outlined above.

\textbf{Step 1. Adaptive Boundary Discretization (Scale-Invariant)}

With unbounded $\Delta$, 
we discretize each $S_i$ proportionally to its own diameter $\diam(S_i)$ rather than $d_{\min}$.
Let $R_i$ be the radius of the smallest circle enclosing $S_i$.
Because $S_i$ is $\alpha$-fat, its perimeter is bounded by $O(R_i \alpha)$.
We place $O(\frac{\alpha}{\epsilon})$ equally spaced Steiner points along $\partial S_i$ 
(spaced by $\delta_i = \epsilon \frac{R_i}{\alpha}$),
plus the neighborhood vertices,
and denote the resulting set by $V_i$.

Note that, after an $O(n h)$-time initial scan, all $V_i$ can be computed as above in $O(\frac{n \alpha}{\epsilon})$ time.
Including the original polygon vertices,
\[
|V|=O\left(n\left(h+\frac{\alpha}{\epsilon}\right)\right).
\]
The following lemma assures us that the error introduced by the above discretization stays small.

\begin{lemma}
The optimal edge sequence on the discretized points $\cup_i{V_i}$ is no longer than $(1 + \epsilon)OPT$,
where $OPT$ is the length of the optimal solution to Seq-TSP-N-Star. 
\end{lemma}

\textbf{Proof}
If an optimal edge sequence $T^*$ enters or exits $S_i$, 
snapping that contact point to the nearest point in $V_i$ costs at most $\delta_i$.
Note that it might be the case that $T^*$ barely grazes a giant neighborhood $S_{big}$ while visiting tiny neighborhoods near $\partial S_{big}$, 
so $OPT \ll R_{big}$.
To handle grazing such a giant neighborhood,
any $S_i$ for which $\diam(S_i) > OPT$ 
(estimated within a factor of 2 via a standard binary search or greedy $O(\log n)$-time approximation) 
cannot be traversed across its full width.
Instead, $T^{*}$ only visits the portion of $\partial S_i$ inside a bounding box $B_0$ of side length $O(OPT)$. 

The bounding box $B_0$ is chosen through a constant-factor estimate $L_0$ of OPT and by anchoring a square of side length $2 L_0$ around a small anchor neighborhood.
Because the optimal edge sequence $T^*$ has total length $OPT$ and must visit every neighborhood at least once, 
every point on the sequence and every boundary contact point where $T^*$ touches a giant neighborhood must lie within distance $OPT$ of every other point on $T^*$.
For more details on how $B_0$ is computed, the interested reader is referred to the full version of the paper.

We then clip $S_i$ to $B_0$ and discretize $\partial S_i \cap B_0$ at scale $\frac{\epsilon}{n} OPT$, 
ensuring discretization error across all $S_i$ is at most $O(\epsilon OPT)$.
\qed

\textbf{Step 2. Guillotine Subdivisions and the $r$-Guillotine Structure Theorem}

Consider an optimal edge sequence $T^*$ on the discrete point sets $V_1, \dots, V_n$, 
where intra-neighborhood hops between points in the same $V_i$ have zero cost 
(represented as zero-weight edges inside $S_i$).

First, draw horizontal and vertical lines through every point in $V$, 
creating a non-uniform grid of $O(|V| \cdot |V|)$ coordinates. 
A guillotine subdivision recursively splits a rectangle $R$ into two sub-rectangles $R_1, R_2$ using either a horizontal or vertical cut line $\ell$ from this grid.

Now suppose the edge sequence $T^*$ crosses a vertical cut line $\ell \cap R$ at $t$ points.
If $t \leq 2 r$, the cut is already sparse and needs no modification.
Otherwise, sort the crossing points along $\ell \cap R$ from bottom to top: $y_1 \leq \dots \leq y_t$.
The $r$-span of $\ell \cap R$ is the vertical segment $\sigma = [y_r, y_{t-r+1}]$.
Figure~\ref{fig:spatial-subdivisions}(b) shows the span for $r=2$.
By Mitchell’s Structure Theorem \cite{Mitchell}, 
we can double the segment $\sigma$ 
(adding two vertical bridging segments along $\ell \cap R$ to re-route the middle crossings) 
so that the modified edge sequence crosses $\ell \cap R$ at most $2 r$ times.

Because the $r$ crossings below $y_r$ and the $r$ crossings above $y_{t-r+1}$ must travel horizontally away from $\ell$,
a geometric charging argument proves that adding these bridging segments across all recursive cuts increases the total length by at most $O(1/r) |T^*| = O(\epsilon OPT)$.

\textbf{Step 3. Adapting the Dynamic Program for Disjoint $\alpha$-Fat Neighborhoods}

In standard TSP, the DP only tracks how sequence edges cross the boundary $\partial R$ of a rectangle $R$. 
With zero-cost internal traversal on unbounded-diameter $S_i$'s, a giant $S_i$ can cross $\partial R$ and re-enter $R$ multiple times. 
We aim to put a bound on the number of neighborhoods that can cross $R$ in a way that affects connectivity.

Small $S_i$'s ($\diam(S_i) \ll \diam(R)$) can only cross  $\partial R$  locally near where they sit. 
Because $T^*$ is converted to an $r$-guillotine edge sequence,
at most $O(r)$ edges cross each of the 4 sides of $\partial R$,
so at most $O(r)$ small $S_i$'s can be "active" on $\partial R$.

As for large $S_i$'s, since they are pairwise disjoint and $\alpha$-fat, 
a classic packing lemma for fat objects proves that at most $O(\alpha^2)$ large $S_i$ (with $\diam(S_i) \geq \diam(R)\)) can intersect $\partial R$ at all.
To see that, notice that a large $S_i$ intersecting $\partial R$ 
contains an inscribed disk of radius $\geq \frac{1}{2 \alpha} \diam(R)$
within distance $\diam(R)$ of $R$, 
and at most $O(\alpha^2)$ disjoint disks of that radius can pack around $R$.

Now that we put a bound on the number of $R$-crossing neighborhoods,
we define the DP state for a rectangle $R$.
To do that, note that each subproblem in the DP is defined by a grid rectangle $R$ (there are $|V|^4$ possible rectangles),
together with the following boundary interface information of size $O(r + \alpha^2)$:

\begin{itemize}
\item Boundary crossings and $r$-spans ($O(r)$ items per side of $R$)
\item Active neighborhood connectivity and visitation ($O(r + \alpha^2)$ neighborhoods)
\item Parity / Matching Information
\end{itemize}

For boundary crossings and $r$-spans,
on each of the 4 sides of $R$ we store the exact grid coordinates of up to $2 r$ edges crossing $R$ plus the endpoints of any $r$-span bridging segments lying along that side.

For active neighborhood connectivity and visitation ,
consider the set $\mathcal{P}_{\partial R}$ of $S_i$ that either:

1. Have an active edge sequence crossing on $\partial R$. 
There are $O(r)$ such $S_i$.

2. Satisfy $\diam(S_i) \geq \diam(R)$ and intersect $\partial R$.
there are $O(\alpha^2)$ such $S_i$.

For each $S_i \in \mathcal{P}_{\partial R}$, define the following:

1. A visitation bit: 1 if $S_i$ has already been visited (at least one point of $V_i$ touched) inside $R$, 0 otherwise.

2. An internal bridge flag: Whether the edge sequence uses a zero-cost internal shortcut through $S_i$ that enters $R$ on one side and exits $R$ on another.

For parity and matching information, 
consider a non-crossing pairing of the at most $8 r$ boundary-crossing points and active boundary-straddling $S_i$'s
indicating which endpoints are connected by edge-subsequence paths inside $R$.
The state may leave up to two endpoints unmatched to represent the endpoints of the open sequence.
The root state requires one connected path with exactly two endpoints, rather than a collection of disjoint subsequences or a closed tour.
Note that any $S_i \subset R \setminus \mathcal{P}_{\partial R}$ must be visited before $R$ is finalized.

Now that we have defined the DP state for a rectangle $R$,
we compute the optimal cost for rectangle $R$.
To do that, note that the DP tries all valid horizontal or vertical grid cut lines $\ell$ splitting $R$ into $R_1, R_2$, 
and all valid interface configurations along $\ell$.
For each of these $\ell$'s, we do the following:

1. Verify that crossing points and $r$-span segments on the shared boundary $\ell$ match between $R_1, R_2$.

2. For any $S_i$ crossing $\ell$, 
merge its visitation bits by OR-ing them and 
update the connected components of the edge sequence across $\ell$ 
(using zero-cost internal connectivity whenever two edges touch the same $S_i$).

3. Sum the optimal costs of $R_1, R_2$ (subtracting any double-counted bridging segment length along $\ell$).

That completes the description of our algorithm.

\subsection{Approximation and Running Time}

The adaptive discretization and the $r$-guillotine structure theorem increase the optimum length by at most $O(\epsilon OPT)$.
Running the construction with a constant-factor rescaling of $\epsilon$ therefore gives a $(1+\epsilon)$-approximation.

The dynamic program processes $O(|V|^4)$ rectangles, and each rectangle has at most
\[
|V|^{O(r)}2^{O(r+\alpha^2)}
\]
boundary states.
Since $r=O(1/\epsilon)$ and
$|V|=O(n(h+\alpha/\epsilon))$, including the $O(hn)$ preprocessing time gives
\[
O(hn)+
|V|^{4+O(r)}2^{O(r+\alpha^2)}
=
O(hn)+
\left[n\left(h+\frac{\alpha}{\epsilon}\right)\right]^{O(1/\epsilon)}
2^{O(\alpha^2)}
\]
for fixed $\epsilon$ and $\alpha$.
This proves Theorem~\ref{thm:seq-arbitrary}.

\section{Conclusions and Future Work}
\label{s:conclusion}

For TSP-N-Star, 
the representative-point construction 
gives a polynomial-time constant-factor approximation 
for pairwise-disjoint star-shaped polygons of arbitrary sizes 
when the polygons and their kernels have bounded fatness and $\frac{\diam(S_i)}{\diam(K_i)} \leq \beta$ for a fixed constant $\beta$.
In addition, we come up with two $(1 + \epsilon)$-approximations for the related problem of Seq-TSP-N-Star.
Specifically, for the case with neighborhoods of similar sizes, we adapted the algorithm in \cite{Rao} to obtain a $(1 + \epsilon)$-approximation in $O(h n\log (h n))$ time,
whilst for the general case we adapted the algorithm in \cite{Mitchell} to obtain a $(1 + \epsilon)$-approximation in
$O(hn)+[n(h+\alpha/\epsilon)]^{O(1/\epsilon)}2^{O(\alpha^2)}$ time.

An important direction for future work is to develop efficient approximation algorithms for more general cases of TSP-N-Star and Seq-TSP-N-Star,
particularly when the input polygons are not assumed to have bounded fatness; that is, when $\alpha$ is part of the input and may be unbounded.

%\begin{thebibliography}{10}
\section*{References}

\bibitem{Antoniadis}
A. Antoniadis, S. Kisfaludi-Bak, B. Laekhanukit, and D. Vaz,
\newblock On the Approximability of the Traveling Salesman Problem with Line Neighborhoods,
\newblock 18th Scandinavian Symposium and Workshops on Algorithm Theory (2022),
\newblock pp. 10:1-21.

\bibitem{Arkin}
E. M. Arkin and R. Hassin, 
\newblock Approximation algorithms for the geometric covering salesman problem, 
\newblock Discrete Applied Mathematics, 55 (1994), 197–218.

\bibitem{Arora}
S Arora,
\newblock Polynomial time approximation schemes for Euclidean traveling salesman and other geometric problems,
\newblock Journal of the ACM (JACM) 45(5): 753-782  (1998).

\bibitem{deBerg}
M. de Berg, J. Gudmundsson, M. J. Katz, C. Levcopoulos, M. H. Overmars, and A. F. van der Stappen,
\newblock TSP with neighborhoods of varying size,
\newblock Journal of Algorithms 57 (1): pp. 22-36 (2005),
\newblock https://doi.org/10.1016/j.jalgor.2005.01.010.

\bibitem{Christofides}
N. Christofides, 
\newblock Worst-case analysis of a new heuristic for the travelling salesman problem. 
\newblock Report 388, Graduate School of Industrial Administration, CMU.

\bibitem{Dumitrescu}
A. Dumitrescu and J. S. B. Mitchell,
\newblock Approximation algorithms for TSP with neighborhoods in the plane,
\newblock Journal of Algorithms 48 (1): pp. 135-159 (2003),
\newblock https://doi.org/10.1016/S0196-6774(03)00047-6.

\bibitem{Golden}
J. Silberholz and B. Golden,
\newblock The Generalized Traveling Salesman Problem: A New Genetic Algorithm Approach,
\newblock In Proc. Extending the Horizons: Advances in Computing, Optimization, and Decision Technologies,
\newblock Operations Research/Computer Science Interfaces Series, vol. 37,
\newblock https://doi.org/10.1007/978-0-387-48793-9\_11.

\bibitem{Gudmundsson}
J. Gudmundsson and C. Levcopoulos,
\newblock A Fast Approximation Algorithm for TSP with Neighborhoods and Red-Blue Separation,
\newblock In Proc. Computing and Combinatorial Conference 1999,
\newblock Lecture Notes in Computer Science, vol. 1627,
\newblock https://doi.org/10.1007/3-540-48686-0\_47.

\bibitem{Iacopo}
I. Gentilini, F. Margot, and K. Shimada,
\newblock The Traveling Salesman Problem with Neighborhoods: MINLP solution, 
\newblock Carnegie Mellon University. Journal contribution,
\newblock https://doi.org/10.1184/R1/6708800.v1.

\bibitem{Karlin}
A.R. Karlin, N. Klein, and S. Oveis Gharan,
\newblock A (slightly) improved approximation algorithm for metric TSP, 
\newblock In Proc. ACM SIGACT Symposium on Theory of Computing (STOC) 2021, pp. 32–45.

\bibitem{Karp}
R.M. Karp, 
\newblock Reducibility among combinatorial problems. 
\newblock Complexity of Computer Computations: pp. 85–103 (1972). 

\bibitem{Karpinski}
M. Karpinski, M. Lampis, and R. Schmied, 
\newblock New inapproximability bounds for TSP.
\newblock Journal of Computer and System Sciences 81(8): pp. 1665–1677 (2015).

\bibitem{Mitchell}
J. S. B. Mitchell,
\newblock A PTAS for TSP with Neighborhoods Among Fat Regions in the Plane,
\newblock In Proc. Symposium on Discrete Algorithms 2007: pp. 11-18.

\bibitem{Rao}
S.B. Rao and W.D. Smith,
\newblock Approximating geometrical graphs via "spanners" and "banyans".
\newblock In Proc. ACM Symposium on Theory of Computing (STOC) 1998: pp. 540–550.

\bibitem{Sahni}
S. Sahni and T. Gonzalez, 
\newblock P-complete approximation problems. 
\newblock Journal of the ACM (JACM) 23(3): pp. 555–565 (1976).

\bibitem{Slavik}
P. Slavik,
\newblock The Errand Scheduling Problem,
\newblock Technical report 97-02, 
\newblock Department of Computer Science and Engineering, SUNY Buffalo, 1997.

\bibitem{Spirkl}
S. Spirkl,
\newblock The guillotine approach for TSP with neighborhoods revisited,
\newblock arXiv:1312.0378,
\newblock https://doi.org/10.48550/arXiv.1312.0378.

\bibitem{Stappen}
A. F. van der Stappen,
\newblock Motion Planning amidst Fat Obstacles,
\newblock Ph.D. Dissertation,
\newblock Department of Computer Science, Utrecht University, Utrecht, Netherlands, 1994.

\bibitem{Toth}
A. Dumitrescu and C. D. Toth.
\newblock The traveling salesman problem for lines, balls and planes,
\newblock ACM Transactions on Algorithms 12 (3): pp. 1-29,
\newblock https://doi.org/10.1145/2850418.

%\end{thebibliography}

\bigskip
\end{document}